\documentclass[11pt]{article}
\usepackage[utf8]{inputenc}
\usepackage[T1]{fontenc}
\usepackage{lmodern}
\usepackage{amsmath,amssymb}
\usepackage{booktabs,longtable,array,calc}
\usepackage{graphicx,float}
\usepackage[margin=1in]{geometry}
\usepackage{xurl}
\usepackage[hidelinks]{hyperref}
\usepackage{caption}

\providecommand{\real}[1]{#1}

\providecommand{\pandocbounded}[1]{#1}
\DeclareUnicodeCharacter{00B2}{\textsuperscript{2}}
\DeclareUnicodeCharacter{00B3}{\textsuperscript{3}}
\DeclareUnicodeCharacter{00B7}{\textperiodcentered}
\DeclareUnicodeCharacter{00B9}{\textsuperscript{1}}
\DeclareUnicodeCharacter{00D7}{\ensuremath{\times}}
\DeclareUnicodeCharacter{0394}{\ensuremath{\Delta}}
\DeclareUnicodeCharacter{03B2}{\ensuremath{\beta}}
\DeclareUnicodeCharacter{2013}{--}
\DeclareUnicodeCharacter{2070}{\textsuperscript{0}}
\DeclareUnicodeCharacter{2074}{\textsuperscript{4}}
\DeclareUnicodeCharacter{2076}{\textsuperscript{6}}
\DeclareUnicodeCharacter{207B}{\textsuperscript{-}}
\DeclareUnicodeCharacter{2192}{\ensuremath{\to}}
\DeclareUnicodeCharacter{2265}{\ensuremath{\geq}}
\hypersetup{pdfauthor={Minjun Park},pdftitle={Nocturnal Rest-to-Activity Transition Dynamics and Depressive Symptoms in NHANES 2013-2014},pdfsubject={Preprint manuscript}}
\title{Nocturnal Rest-to-Activity Transition Dynamics and Depressive Symptoms in NHANES 2013-2014}
\author{Minjun Park\\School of Medicine, Sapporo Medical University, Sapporo, Japan\\ORCID: \href{https://orcid.org/0009-0002-5305-3491}{0009-0002-5305-3491}}
\date{}
\begin{document}
\maketitle
\begin{abstract}
Wrist actigraphy can describe nocturnal rest--activity organization beyond average activity, but within-night state transitions remain under-studied in population samples. Using NHANES 2013--2014, we examined whether nocturnal rest-to-activity transition probability (P01), a movement-defined temporal statistic, was cross-sectionally associated with depressive symptom burden. P01 was calculated from complete, clock-aligned 10-minute blocks within a fixed 22:00--06:00 window; a transition required exact temporal adjacency, and states were defined by each participant's median block activity. P01 is not a circadian phase, period, or amplitude measure. PHQ-9 was scored from all nine items. HC3 ordinary least-squares models adjusted for age, sex, and BMI (Model 1; N=4,508) and additionally for poverty-income ratio, self-reported weekday sleep duration, and an actigraphy-derived WASO proxy (Model 2; N=4,048). P01 was positively associated with PHQ-9 in Model 1 (β=10.12663, 95\% CI 7.35564--12.89762) and Model 2 (β=5.72278, 95\% CI 2.47934--8.96622). Survey-weighted Model 2 was directionally consistent (β=5.86690, p=0.0200). In exploratory five-fold cross-validation, adding P01 to demographic predictors increased out-of-fold AUC from 0.613 to 0.632 (Δ=0.018, 95\% CI 0.008--0.030). The association is cross-sectional; discrimination was modest and external validation is absent.

\end{abstract}
\vspace{-0.6em}
\bigskip
\section{Introduction}\label{introduction}

Biological rhythm research is increasingly concerned with how behavior is organized in time, not only with how much activity occurs. Wrist actigraphy offers a practical way to record rest and activity in everyday environments over consecutive days, and it has been used to describe sleep timing, 24-hour rhythm amplitude, and day-to-day regularity (Ancoli-Israel et al.~2003). These recordings are behavioral: they do not directly measure the physiological signals used to stage sleep or the endogenous clock. Their value lies in describing temporal structure that can be compared across populations and settings.

Disturbed sleep and altered rest--activity patterns are common in depression. A meta-analysis of longitudinal studies found that insomnia among initially non-depressed people was associated with later depression, although intervening variables were not consistently addressed (Baglioni et al.~2011). Prospective evidence also links short and long sleep duration with subsequent depression (Zhai et al.~2015). In a systematic review, depressed patients showed lower daytime activity than controls, and activity changed with treatment, but methods varied and community-based evidence was limited (Burton et al.~2013). These findings motivate careful description of rest--activity behavior without implying that any single actigraphy feature identifies a depressive disorder.

Rest--activity organization is multidimensional. Duration and continuity of sleep, mean activity, the amplitude and timing of 24-hour rhythms, and regularity across days are related but not interchangeable. Hori et al.~(2016) examined sleep duration, wake after sleep onset, sleep fragmentation, and cosinor-derived rhythm measures in depressed outpatients, reporting lower rhythm-adjusted mean activity and dampened amplitude alongside sleep disturbance. In UK Biobank, lower accelerometer-derived relative amplitude was associated with lifetime major depressive disorder after adjustment for overall mean acceleration (Lyall et al.~2018). The sleep regularity index compares sleep/wake states at time points 24 hours apart rather than measuring accumulated duration (Phillips et al.~2017). These approaches show why duration, activity magnitude, circadian rhythmicity, and between-day regularity should not be treated as interchangeable.

Within-night sequential switching offers a further, explicitly local description. Cumulative duration and mean activity do not specify the order in which lower- and higher-activity periods occur: similar totals can arise from consolidated periods or repeated alternation. Probabilistic state-transition analysis has already been used to quantify rest--activity fragmentation in community-dwelling older adults (Lim et al.~2011), and sleep fragmentation was included in the outpatient depression study described above (Hori et al.~2016). This precedent motivates a transparent transition summary alongside conventional sleep-related measures. A review of smartphone-based digital phenotyping in depression found frequent reliance on time-averaged features and suggested that more direct attention to temporal dynamics may be useful (Leaning et al.~2024). Recent population work has also evaluated multiple wearable-derived physical-behavior features in classifying depressive symptoms (Sameh et al.~2026). This broader context motivates feature evaluation without establishing the practical value of any particular wearable-derived measure.

We therefore examined nocturnal rest-to-activity transition probability (P01) in NHANES 2013--2014. P01 is the proportion of eligible adjacent block pairs beginning in a relatively lower-activity state that end in a relatively higher-activity state, using participant-specific median thresholds and complete, clock-aligned 10-minute blocks within a fixed 22:00--06:00 window. Only exactly contiguous blocks within the same night contribute; missing or invalid blocks, temporal gaps, and night boundaries cannot be bridged. These are movement-defined states, not physiological sleep and wake classifications. P01 describes within-night transition structure; it is not a measure of circadian phase, period, or amplitude, and it should not be interpreted as a circadian rhythm marker. Our primary question was whether P01 was cross-sectionally associated with continuous PHQ-9 symptom burden after demographic and sleep-related adjustment. Primary inference used ordinary least squares with HC3 heteroskedasticity-robust standard errors; survey-design and alternative temporal-resolution analyses assessed sensitivity. Because the primary models were unweighted, they were not interpreted as design-based population estimates. Incremental out-of-fold discrimination of PHQ-9 scores of 10 or higher was a secondary, exploratory question. The study evaluates a simple complementary behavioral descriptor, not causality, superiority to established sleep measures, or suitability for diagnosis or screening.

\section{Methods}\label{methods}

\subsection{Study design and data source}\label{study-design-and-data-source}

This cross-sectional secondary analysis combined NHANES 2013--2014 physical activity monitor (PAM) minute data and demographic, examination, sleep-questionnaire, and depression-questionnaire data. PAM minute activity is reported as Monitor-Independent Movement Summary (MIMS; PAXMTSM), an open-source device-independent acceleration summary metric (John et al.~2019). NHANES data are publicly available and de-identified (Centers for Disease Control and Prevention, National Center for Health Statistics {[}CDC/NCHS{]} n.d.-a, n.d.-b, n.d.-c). NHANES 2013--2014 was conducted as a continuation of NCHS Research Ethics Review Board Protocol \#2011-17; participants provided informed consent under the parent NHANES protocol. This secondary analysis used publicly available, de-identified data and involved no additional participant contact.

\subsection{Analytic cohort}\label{analytic-cohort}

The protocol wear window comprised the seven full wear days, PAXDAYD 2--8. An adequate day required PAXQFD=0 and at least 600 valid wear minutes (PAXVMD); participants were retained with at least four adequate days, including at least one adequate weekend day. The eligible cohort comprised 4,882 participants. Model-specific complete-case samples were smaller because outcome and covariate availability differed; model Ns are reported separately.

\subsection{Depressive symptoms}\label{depressive-symptoms}

The PHQ-9 was scored as the sum of DPQ010 through DPQ090. Responses coded 7 or 9 and other invalid responses were treated as missing; all nine items were required for a score, which ranged from 0 to 27. DPQ100 was not included. Continuous PHQ-9 was the primary outcome. PHQ-9 ≥10 was the secondary binary outcome for exploratory discrimination, not a clinical diagnosis (Kroenke et al.~2001; CDC/NCHS n.d.-a).

\subsection{Nocturnal rest-to-activity transition probability}\label{nocturnal-rest-to-activity-transition-probability}

We used minute-level MIMS activity (PAXMTSM) from NHANES PAM files. Local time was reconstructed from participant-specific PAXFTIME and the elapsed 80-Hz sample coordinate PAXSSNMP, rather than row order. A minute was eligible only when PAXQFM equaled 0, PAXMTSM was finite and nonnegative, PAXTSM equaled 60 seconds, and its reconstructed time was minute-aligned. For the primary measure, eligible minutes were summed into clock-aligned, non-overlapping 10-minute blocks. A block was retained only when all ten distinct, consecutive minute records were present and valid; incomplete blocks were excluded without imputation.

The participant-specific activity threshold was the median summed activity across that participant's complete blocks at the selected resolution. Each complete block was classified as state 0 (activity at or below the threshold) or state 1 (above the threshold). The nocturnal window was fixed at 22:00--06:00: the evening segment (22:00--24:00) and following morning (00:00--06:00) were assigned to the same night. Blocks were ordered by reconstructed time within night. An edge was eligible only when the next block began exactly one resolution interval later. Thus, no transition crossed daylight, a missing or invalid block, a temporal gap, or a night boundary.

P01 was the number of eligible state 0→1 transitions divided by the number of eligible outgoing edges whose current state was 0, pooled across eligible nights. A zero denominator yielded a missing P01. The primary resolution was 10 minutes; 5-, 30-, and 60-minute resolutions were evaluated separately as sensitivity analyses. Rest and active denote relative movement categories, not polysomnographic sleep and wake stages. Because the window and threshold are fixed relative to each participant, P01 summarizes local within-night switching rather than circadian phase, rhythm amplitude, or period.

\subsection{Covariates and sleep measures}\label{covariates-and-sleep-measures}

Model 1 included age, sex, and BMI. Model 2 additionally included poverty-income ratio (PIR), self-reported usual weekday/workday sleep duration from SLD010H, and an actigraphy-derived WASO proxy based on predicted wear/sleep labels (PAXPREDM). SLD010H is self-reported duration, not actigraphy-derived sleep duration (CDC/NCHS n.d.-c). The PAXPREDM measure is a proxy and was not independently validated as WASO. Continuous covariates other than P01 were standardized within each model's complete-case sample; sex was categorical. P01 remained on its raw 0--1 probability scale.

\subsection{Statistical analysis}\label{statistical-analysis}

The primary analysis used ordinary least squares (OLS) with HC3 heteroskedasticity-robust standard errors. Model 1 was PHQ-9 \textasciitilde{} P01 + age + sex + BMI. Model 2 added PIR, self-reported weekday/workday sleep duration, and the actigraphy-derived WASO proxy. Coefficients, HC3 standard errors, 95\% confidence intervals, and two-sided p-values are reported. Because P01 is scaled from 0 to 1, its coefficient represents a one-unit increase; for interpretability, effects for a +0.01 probability-unit difference are also reported. These unweighted HC3 estimates are not design-based population estimates.

For exploratory discrimination of PHQ-9 ≥10, we compared a demographic baseline (age, sex, BMI), P01 alone, and demographics plus P01 using stratified five-fold cross-validation. AUCs were calculated from out-of-fold predictions; paired bootstrap resampling of those predictions estimated confidence intervals for the combined-versus-baseline AUC difference. Discrimination results are exploratory and do not constitute model validation or evidence for practical decisions.

\section{Results}\label{results}

\subsection{Analytic cohort}\label{analytic-cohort-1}

The wear-qualified cohort included 4,882 participants, all with a 10-minute P01 value. The primary Model 1 complete-case sample was 4,508; the extended Model 2 sample was 4,048. Table 1 presents cohort characteristics. PHQ-9 groups include only participants with complete scores; the overall column also includes participants without a complete score.

\textbf{Table 1. Analytic cohort characteristics.} Continuous variables are mean (SD), with available-case n shown; female percentages use the column participant count. PHQ-9 groups contain 4,546 participants with complete scores; 336 participants without a complete score appear only in the overall column. Available-case denominators vary by characteristic and are not model complete-case Ns. SLD010H measures self-reported usual weekday/workday sleep duration. The actigraphy-derived WASO proxy used in Model 2 is not summarized here because participant-level values were unavailable for descriptive tabulation.

{\def\LTcaptype{none} % do not increment counter
\begin{longtable}[]{@{}
  >{\raggedright\arraybackslash}p{(\linewidth - 6\tabcolsep) * \real{0.2000}}
  >{\raggedleft\arraybackslash}p{(\linewidth - 6\tabcolsep) * \real{0.2667}}
  >{\raggedleft\arraybackslash}p{(\linewidth - 6\tabcolsep) * \real{0.2667}}
  >{\raggedleft\arraybackslash}p{(\linewidth - 6\tabcolsep) * \real{0.2667}}@{}}
\toprule\noalign{}
\begin{minipage}[b]{\linewidth}\raggedright
Characteristic
\end{minipage} & \begin{minipage}[b]{\linewidth}\raggedleft
Overall
\end{minipage} & \begin{minipage}[b]{\linewidth}\raggedleft
PHQ-9 \textless10
\end{minipage} & \begin{minipage}[b]{\linewidth}\raggedleft
PHQ-9 ≥10
\end{minipage} \\
\midrule\noalign{}
\endhead
\bottomrule\noalign{}
\endlastfoot
Participants, N & 4,882 & 4,112 & 434 \\
Female, n (\%) & 2,641 (54.1\%) & 2,151 (52.3\%) & 293 (67.5\%) \\
Age, years & 48.0 (18.3); n=4,882 & 47.6 (18.4); n=4,112 & 50.4 (17.2); n=434 \\
BMI, kg/m² & 29.1 (7.2); n=4,836 & 28.9 (6.9); n=4,078 & 31.6 (9.5); n=430 \\
Poverty-income ratio & 2.45 (1.64); n=4,527 & 2.56 (1.65); n=3,835 & 1.74 (1.34); n=398 \\
Self-reported usual weekday sleep, hours & 6.9 (1.4); n=4,877 & 6.9 (1.4); n=4,108 & 6.5 (1.8); n=433 \\
P01, 10-minute resolution & 0.073 (0.051); n=4,882 & 0.072 (0.050); n=4,112 & 0.085 (0.050); n=434 \\
PHQ-9 score & 3.3 (4.4); n=4,546 & 2.2 (2.5); n=4,112 & 14.2 (3.8); n=434 \\
\end{longtable}
}

\subsection{Primary association of P01 with PHQ-9}\label{primary-association-of-p01-with-phq-9}

P01 was positively associated with continuous PHQ-9 in both HC3 OLS models. Model 1 (N=4,508) estimated β=10.1266279289 (HC3 SE=1.41342, 95\% CI 7.35564--12.89762, p=9.07×10⁻¹³), corresponding to 0.10127 PHQ-9 points per +0.01 P01. Model 2 (N=4,048) estimated β=5.7227824413 (HC3 SE=1.65435, 95\% CI 2.47934--8.96622, p=5.47×10⁻⁴), or 0.05723 points per +0.01 P01. Table 2 presents the primary estimates.

\textbf{Table 2. Primary HC3 OLS models for continuous PHQ-9.} Covariates other than P01 were standardized within each model's complete-case sample. P01 is on its raw 0--1 probability scale; the final column shows the estimated PHQ-9 difference per +0.01 P01.

{\def\LTcaptype{none} % do not increment counter
\begin{longtable}[]{@{}lrrrrrr@{}}
\toprule\noalign{}
Model & N & P01 β & HC3 SE & 95\% CI & p & Per +0.01 \\
\midrule\noalign{}
\endhead
\bottomrule\noalign{}
\endlastfoot
Model 1 & 4,508 & 10.127 & 1.413 & 7.356--12.898 & 9.07×10⁻¹³ & 0.101 \\
Model 2 & 4,048 & 5.723 & 1.654 & 2.479--8.966 & 5.47×10⁻⁴ & 0.057 \\
\end{longtable}
}

\subsection{Survey-weighted sensitivity}\label{survey-weighted-sensitivity}

The survey-weighted sensitivity analysis used WTMEC2YR with SDMVSTRA and SDMVPSU, following NCHS analytic guidance (CDC/NCHS 2018). Model 2 remained positive (β=5.8668977012, 95\% CI 1.54967--10.18413, p=0.0200; N=4,048), consistent in direction with the primary HC3 result. Model 1 was also positive (β=10.19673, 95\% CI 6.12162--14.27184, p=0.000240; N=4,508). Estimates are reported in Supplementary Table S1.

\subsection{Exploratory cross-validated discrimination}\label{exploratory-cross-validated-discrimination}

Using stratified five-fold cross-validation and out-of-fold predictions, AUC was 0.613 for the demographic baseline, 0.591 for P01 alone, and 0.632 for demographics plus P01. The paired combined-versus-baseline increment was 0.0182405306 (95\% CI 0.008--0.030). This statistically detectable increase was modest; P01 alone did not exceed the demographic baseline. Figure 1 shows the cross-validated ROC results.

\begin{figure}[H]
\centering
\pandocbounded{\includegraphics[width=0.9\linewidth,keepaspectratio]{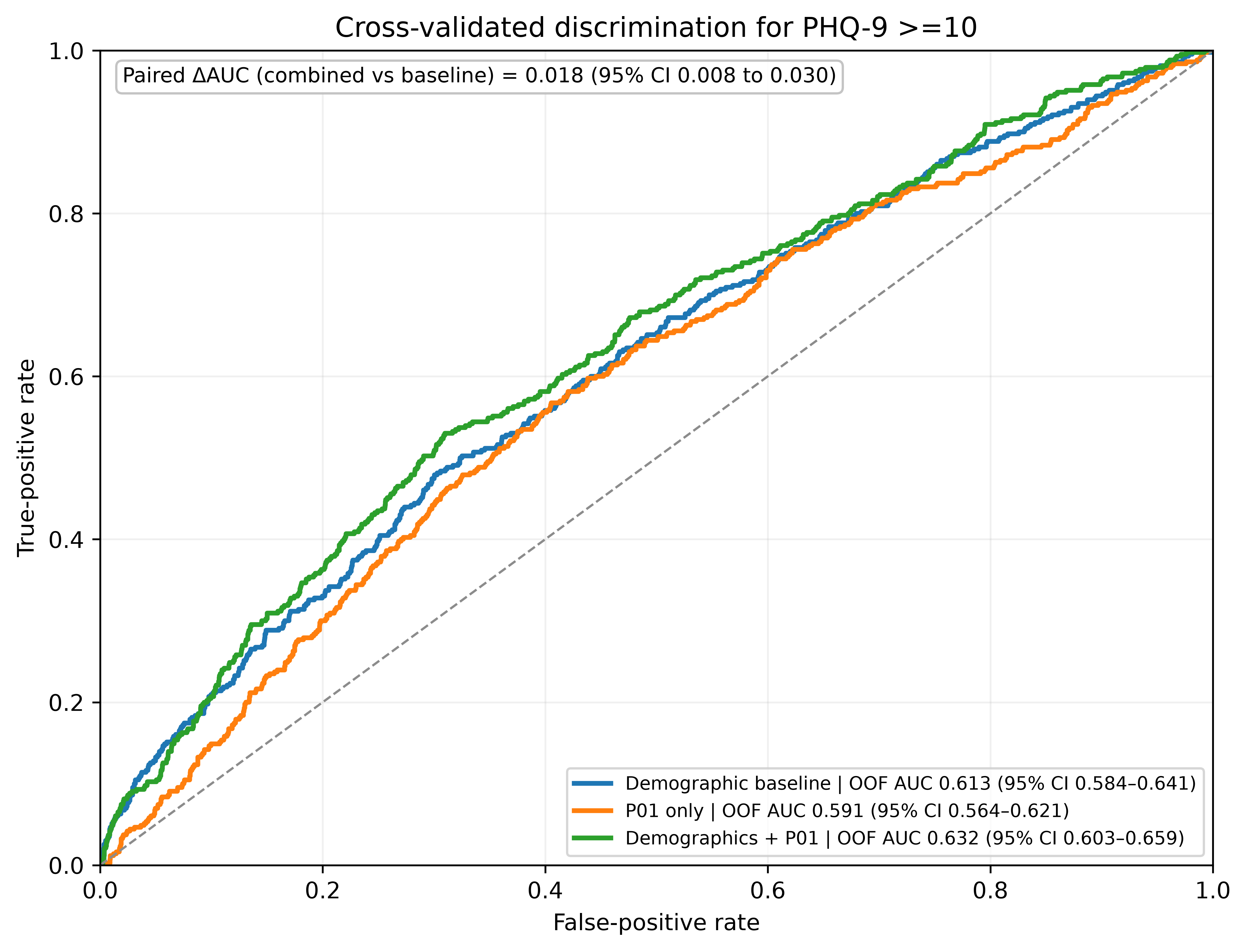}}
\caption{Stratified five-fold out-of-fold ROC curves for PHQ-9 ≥10: demographic baseline, P01 alone, and demographics plus P01. The paired bootstrap interval is for the combined-versus-baseline AUC difference.}
\end{figure}

\subsection{Temporal-resolution sensitivity}\label{temporal-resolution-sensitivity}

Associations remained positive at each tested resolution: 5 minutes β=11.23806 (95\% CI 8.31263--14.16348), 10 minutes β=10.12663 (7.35564--12.89762), 30 minutes β=7.24560 (4.98656--9.50464), and 60 minutes β=4.41545 (2.50630--6.32461); each model had N=4,508. Coefficient magnitude decreased at coarser resolutions. These are distinct resolutions, not interchangeable measurements. Supplementary Table S2 gives the estimates; Figure 2 plots effects per +0.01 P01.

\begin{figure}[H]
\centering
\pandocbounded{\includegraphics[width=0.9\linewidth,keepaspectratio]{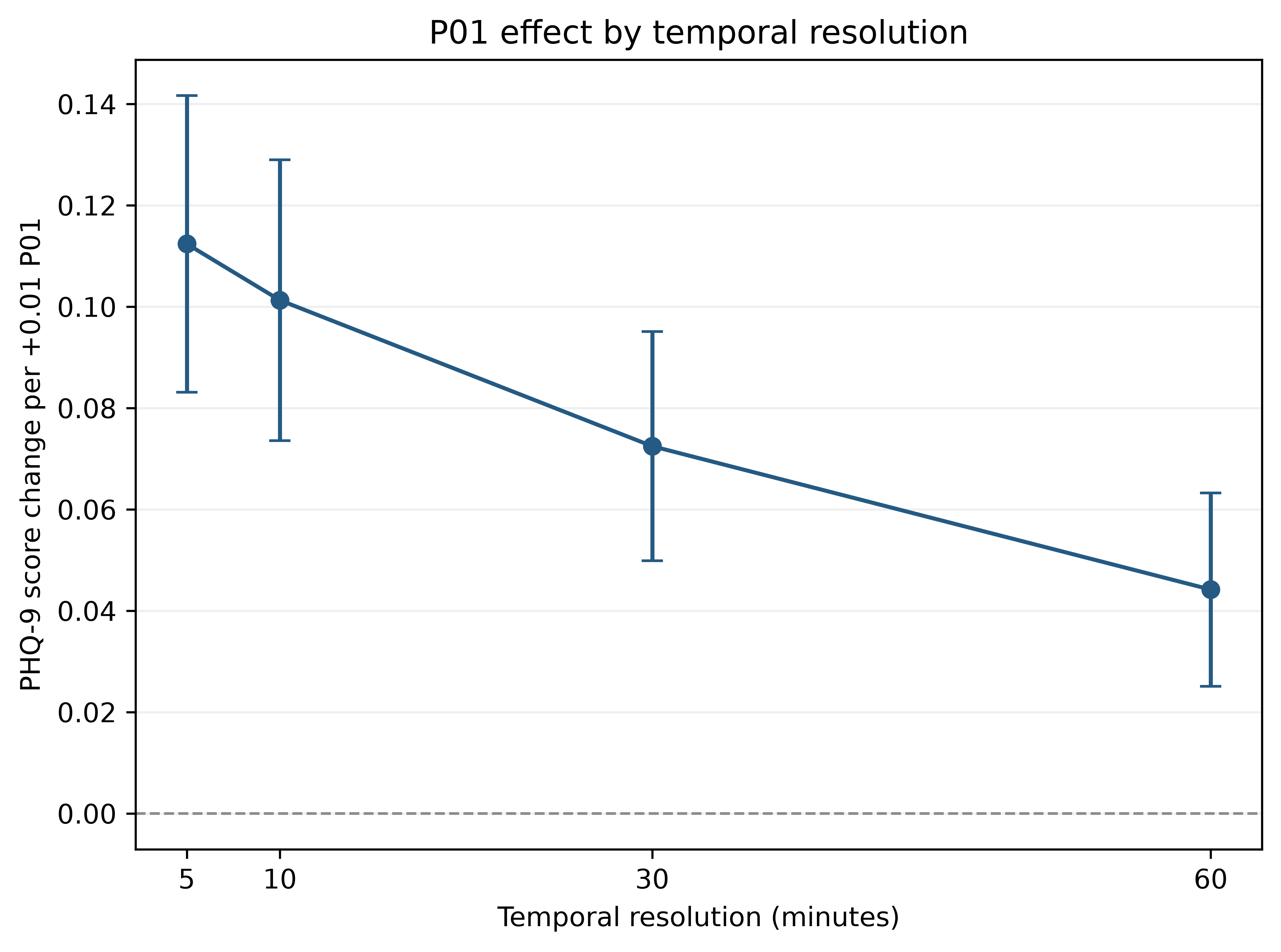}}
\caption{P01 association by temporal resolution; point estimates and HC3 95\% confidence intervals are shown as PHQ-9 score change per +0.01 P01.}
\end{figure}

\section{Discussion}\label{discussion}

\subsection{Principal finding and magnitude}\label{principal-finding-and-magnitude}

In this cross-sectional NHANES 2013--2014 analysis, higher nocturnal rest-to-activity transition probability was associated with greater depressive symptom burden. In Model 2, which included demographic, socioeconomic, and sleep-related covariates, the P01 coefficient was 5.7227824413 (95\% CI 2.47934--8.96622; N=4,048). Because P01 is expressed on a 0--1 scale, the corresponding estimate was 0.05723 PHQ-9 points per +0.01 probability-unit difference. This scaling is essential: statistical support for an association does not imply a large symptom difference or practical importance for an individual. The smaller estimate after extended adjustment is compatible with overlap among measured correlates, but Model 1 and Model 2 used different complete-case samples. Their contrast therefore should not be interpreted as a mediation analysis. The result supports examining nocturnal movement organization as a complementary behavioral correlate of depressive symptoms, rather than treating P01 as a diagnostic marker. Adjustment for sleep duration and the WASO proxy does not establish that P01 captures a distinct biological process, nor does the observed association identify whether movement differences precede, follow, or share determinants with depressive symptoms.

\subsection{Relation to biological-rhythm and rest--activity literature}\label{relation-to-biological-rhythm-and-restactivity-literature}

The findings fit within actigraphic evidence linking depression with altered rest--activity patterns, including reduced activity and sleep fragmentation (Hori et al.~2016). Probabilistic transition analysis also has established precedents for quantifying rest--activity fragmentation (Lim et al.~2011); the contribution here is the explicit application of a defined nocturnal P01 measure to questionnaire-based symptom burden. Its denominator conditions on eligible outgoing edges from the lower-activity state, so it does not simply count movements or measure the proportion of the night spent active. P01 describes the ordering of relatively lower- and higher-activity blocks, not total sleep duration, average movement, or between-day sleep regularity. In NHANES 2011--2014, Zhao et al.~(2026) associated accelerometer-derived sleep irregularity with depressive symptoms using survey-weighted analyses. That comparison supports considering temporal organization alongside duration, but the different measures and analytic samples preclude interpreting the present result as replication of the same exposure or evidence of superiority.

The distinction from circadian measures is important. Relative amplitude and cosinor parameters summarize 24-hour rhythmicity; P01 summarizes adjacent-block switching within a fixed nocturnal window. A person can have preserved 24-hour amplitude and still show frequent within-night transitions, or vice versa. P01 therefore complements, but does not replace, circadian and sleep-continuity measures. This distinction also limits interpretation: a fixed 22:00--06:00 window cannot establish circadian phase, and P01 should not be described as a circadian rhythm measure.

Digital-phenotyping studies have combined wearable and smartphone signals to estimate depressive symptom severity, sometimes alongside self-reported mood (Pedrelli et al.~2020; Moshe et al.~2021). Sameh et al.~(2026) examined multiple wearable-derived physical-behavior metrics in a Finnish population cohort; their feature-rich classification approach differs from the present single-measure association analysis. Leaning et al.~(2024) identified frequent reliance on time-averaged smartphone features and suggested greater attention to temporal dynamics. Together, these studies motivate evaluating interpretable temporal features, without assuming that additional features necessarily improve practically relevant performance. Differences in sensors, populations, outcomes, and validation strategies also make direct comparisons of reported accuracy inappropriate.

\subsection{Robustness and interpretation}\label{robustness-and-interpretation}

HC3 standard errors address heteroskedasticity in regression inference (MacKinnon and White 1985), but do not remove confounding, measurement error, selection bias, or the need to consider the complex sampling design. The primary unweighted estimates therefore should not be presented as design-based population estimates. Incorporating examination weights, strata, and primary sampling units produced a positive Model 2 coefficient of 5.8668977012 (p=0.0200), supporting directional consistency rather than resolving every source of uncertainty (CDC/NCHS 2018).

Associations were positive at 5-, 10-, 30-, and 60-minute resolutions, with smaller coefficient magnitudes at coarser resolutions. This pattern indicates that the direction was not confined to the primary 10-minute specification. However, changing block duration changes the movement summaries, relative-state assignments, and opportunities for adjacent transitions. The resulting probabilities are not interchangeable measurements, and their coefficients should not be interpreted as identifying an optimal physiological timescale. These sensitivity analyses delimit the observed association; they do not establish invariance to all defensible definitions of nocturnal activity. For biological rhythm research, the resolution dependence is itself informative: the temporal grain at which rest--activity switching is summarized changes the apparent association, so reporting the resolution is essential for comparability.

\subsection{Exploratory discrimination}\label{exploratory-discrimination}

Out-of-fold discrimination for PHQ-9 ≥10 was modest: AUC was 0.591 for P01 alone, 0.613 for demographics, and 0.632 for demographics plus P01. The paired increment was 0.018 (95\% CI 0.008--0.030). Although the interval supports a positive increment in this analysis, the small improvement should be distinguished from useful decision support. P01 alone did not outperform the demographic baseline. The comparator included age, sex, and BMI, not a comprehensive set of clinical or sleep predictors; the increment therefore does not establish added value beyond those richer alternatives. Moreover, the comparison concerned questionnaire-defined symptom status, not a clinician-established diagnosis.

Cross-validation provides an internal exploratory assessment, not evidence that performance transfers to another population or setting. Reviews of depression digital phenotyping and youth mobile-health prediction have emphasized missing-data challenges, limited external validation, and the need for rigorous evaluation before digital measures enter psychiatric care (Leaning et al.~2024; Patel et al.~2025). P01 may have value as a complementary epidemiological descriptor, but these results do not establish screening thresholds, diagnostic utility, or benefit from acting on P01. External evaluation would be necessary before considering any practical application.

\subsection{Strengths}\label{strengths}

The study draws on a large public dataset with standardized depression questionnaires and wrist-monitoring records. Its principal methodological strength is an inspectable definition: states are assigned to complete clock-aligned blocks, and transitions require exact temporal adjacency within the same nocturnal window. Missing or invalid blocks, daylight intervals, and night boundaries are not bridged. This makes the behavioral quantity explicit rather than dependent on record ordering alone.

Survey-weighted and temporal-resolution sensitivities provide complementary checks on interpretation. Reproducible, versioned analysis code and accompanying result files support scrutiny of the reported findings. Public access allows other investigators to inspect how each exclusion and adjacency rule defines the exposure and to distinguish implementation choices from population differences. Transparency facilitates evaluation; it does not substitute for independent replication.

\subsection{Limitations}\label{limitations}

Several limitations constrain interpretation. The cross-sectional design cannot establish temporal order or causal effects, and PHQ-9 measures reported symptoms rather than clinical diagnosis. The fixed 22:00--06:00 window may include waking activity or omit sleep for participants with different schedules or chronotypes. Because the window is fixed, P01 cannot be interpreted as a circadian phase marker, and it may misclassify the nocturnal period for shift workers or people with delayed or advanced sleep timing. A participant-specific median defines relative movement states, so identical labels need not represent identical absolute activity levels across individuals. These states are not polysomnographic sleep stages or directly observed awakenings, consistent with the broader limitations of movement-based sleep assessment (Ancoli-Israel et al.~2003).

Residual confounding may include comorbidity, medication use, substance use, work schedules, and other influences on sleep and mood. PAM participation, adequate-wear requirements, and complete-case selection may also limit generalizability. Examination weights do not necessarily address component nonresponse or all selection introduced by analytic eligibility requirements (CDC/NCHS 2018). The PAXPREDM-derived WASO measure is a proxy without independent validation here, while SLD010H records self-reported usual weekday/workday sleep duration; neither eliminates uncertainty about sleep-related confounding. Finally, no external validation was performed. The findings therefore support further research on a clearly specified nocturnal movement measure, with longitudinal assessment and independent replication needed to determine its reproducibility and relevance beyond this sample.

\subsection{Implications for biological rhythm research}\label{implications-for-biological-rhythm-research}

Within biological rhythm research, P01 offers a simple way to summarize one aspect of temporal organization: the local ordering of rest and activity states within the night. It is not a substitute for circadian phase assessment, 24-hour rhythm modeling, or polysomnography. Its value is complementary and methodological: the definition is transparent, the temporal resolution is explicit, and the measure can be reproduced from publicly available minute-level data. Whether this within-night transition structure adds information beyond established rhythm and sleep measures is an empirical question that requires external validation and comparison with richer models. The present cross-sectional association is a starting point for that work, not evidence for a new rhythm marker or a practical tool.

\section{Conclusion}\label{conclusion}

Higher nocturnal rest-to-activity transition probability was cross-sectionally associated with greater depressive symptom burden in NHANES 2013--2014, with positive survey-weighted and temporal-resolution sensitivity results. The association was modest in discrimination terms and cannot establish causality. P01 should be regarded as a transparent, movement-defined summary of within-night temporal structure that complements, rather than replaces, circadian and sleep measures. Independent longitudinal and external validation is needed before its relevance beyond this sample can be determined.

\section*{Declarations}

\subsection*{Ethics approval and consent to participate}

NHANES 2013--2014 was conducted as a continuation of NCHS Research Ethics Review Board Protocol \#2011-17. Participants provided informed consent under the parent NHANES protocol. This secondary analysis used publicly available, de-identified data; no additional participant contact occurred.

\subsection*{Consent for publication}

Not applicable.

\subsection*{Funding}

No specific grant was received from any funding agency in the public, commercial, or not-for-profit sectors.

\subsection*{Disclosure statement}

The author reports there are no competing interests to declare.

\subsection*{Data availability statement}

NHANES 2013-2014 data are publicly available from the U.S. Centers for Disease Control and Prevention, National Center for Health Statistics: \url{https://wwwn.cdc.gov/nchs/nhanes/continuousnhanes/default.aspx?BeginYear=2013}. Analysis code and study outputs are available at \url{https://github.com/0ArchLinux0/Nocturnal-Rest-Activity-Transition-Instability_NHANES-2013-2014}.

\subsection*{Author contributions}

Minjun Park: Conceptualization, data curation, formal analysis, investigation, methodology, project administration, software, validation, visualization, writing -- original draft, writing -- review \& editing.

\subsection*{Acknowledgements}

The author acknowledges NCHS/CDC for providing the NHANES 2013-2014 data. The conclusions are those of the author and do not represent the official position of NCHS or CDC.

\subsection*{Declaration of generative AI use}

OpenAI ChatGPT was used for language refinement and structural editing of author-prepared text. The version used for the final editing pass was GPT-5.6 Sol (accessed 5 November 2026). The author confirmed the originality and accuracy of the manuscript, verified the references, reviewed and edited all AI-assisted output, and checked the applicable terms of use and suitability of the tool for publication. The author takes full responsibility for the integrity and accuracy of the entire content.

\section*{References}

Ancoli-Israel S et al.~2003. The role of actigraphy in the study of sleep and circadian rhythms. Sleep. 26(3):342--392. \url{https://doi.org/10.1093/sleep/26.3.342}

Baglioni C et al.~2011. Insomnia as a predictor of depression: a meta-analytic evaluation of longitudinal epidemiological studies. J Affect Disord. 135(1--3):10--19. \url{https://doi.org/10.1016/j.jad.2011.01.011}

Burton C et al.~2013. Activity monitoring in patients with depression: a systematic review. J Affect Disord. 145(1):21--28. \url{https://doi.org/10.1016/j.jad.2012.07.001}

{[}CDC/NCHS{]} Centers for Disease Control and Prevention, National Center for Health Statistics. 2018. National Health and Nutrition Examination Survey: analytic guidelines, 2011--2014 and 2015--2016. Hyattsville (MD): National Center for Health Statistics. \url{https://wwwn.cdc.gov/nchs/data/nhanes/analyticguidelines/11-16-analytic-guidelines.pdf}

{[}CDC/NCHS{]} Centers for Disease Control and Prevention, National Center for Health Statistics. {[}date unknown{]}-a. NHANES 2013--2014: mental health - depression screener (DPQ\_H): data documentation, codebook, and frequencies. Hyattsville (MD): National Center for Health Statistics; {[}accessed 2026 Nov 4{]}. \url{https://wwwn.cdc.gov/Nchs/Data/Nhanes/Public/2013/DataFiles/DPQ_H.htm}

{[}CDC/NCHS{]} Centers for Disease Control and Prevention, National Center for Health Statistics. {[}date unknown{]}-b. NHANES 2013--2014: physical activity monitor - minute (PAXMIN\_H): data documentation, codebook, and frequencies. Hyattsville (MD): National Center for Health Statistics; {[}accessed 2026 Nov 4{]}. \url{https://wwwn.cdc.gov/Nchs/Data/Nhanes/Public/2013/DataFiles/PAXMIN_H.htm}

{[}CDC/NCHS{]} Centers for Disease Control and Prevention, National Center for Health Statistics. {[}date unknown{]}-c.~NHANES 2013--2014: sleep disorders (SLQ\_H): data documentation, codebook, and frequencies. Hyattsville (MD): National Center for Health Statistics; {[}accessed 2026 Nov 4{]}. \url{https://wwwn.cdc.gov/Nchs/Data/Nhanes/Public/2013/DataFiles/SLQ_H.htm}

Hori H et al.~2016. 24-h activity rhythm and sleep in depressed outpatients. J Psychiatr Res. 77:27--34. \url{https://doi.org/10.1016/j.jpsychires.2016.02.022}

John D, Tang Q, Albinali F, Intille S. 2019. An open-source monitor-independent movement summary for accelerometer data processing. J Meas Phys Behav. 2(4):268--281. \url{https://doi.org/10.1123/jmpb.2018-0068}

Kroenke K, Spitzer RL, Williams JB. 2001. The PHQ-9: validity of a brief depression severity measure. J Gen Intern Med. 16(9):606--613. \url{https://doi.org/10.1046/j.1525-1497.2001.016009606.x}

Leaning IE et al.~2024. From smartphone data to clinically relevant predictions: a systematic review of digital phenotyping methods in depression. Neurosci Biobehav Rev.~158:105541. \url{https://doi.org/10.1016/j.neubiorev.2024.105541}

Lim AS et al.~2011. Quantification of the fragmentation of rest-activity patterns in elderly individuals using a state transition analysis. Sleep. 34(11):1569--1581. \url{https://doi.org/10.5665/sleep.1400}

Lyall LM et al.~2018. Association of disrupted circadian rhythmicity with mood disorders, subjective wellbeing, and cognitive function: a cross-sectional study of 91 105 participants from the UK Biobank. Lancet Psychiatry. 5(6):507--514. \url{https://doi.org/10.1016/S2215-0366(18)30139-1}

MacKinnon JG, White H. 1985. Some heteroskedasticity-consistent covariance matrix estimators with improved finite sample properties. J Econom. 29(3):305--325. \url{https://doi.org/10.1016/0304-4076(85)90158-7}

Moshe I et al.~2021. Predicting symptoms of depression and anxiety using smartphone and wearable data. Front Psychiatry. 12:625247. \url{https://doi.org/10.3389/fpsyt.2021.625247}

Patel J, Hung C, Katapally TR. 2025. Evaluating predictive artificial intelligence approaches used in mobile health platforms to forecast mental health symptoms among youth: a systematic review. Psychiatry Res. 343:116277. \url{https://doi.org/10.1016/j.psychres.2024.116277}

Pedrelli P et al.~2020. Monitoring changes in depression severity using wearable and mobile sensors. Front Psychiatry. 11:584711. \url{https://doi.org/10.3389/fpsyt.2020.584711}

Phillips AJK et al.~2017. Irregular sleep/wake patterns are associated with poorer academic performance and delayed circadian and sleep/wake timing. Sci Rep.~7(1):3216. \url{https://doi.org/10.1038/s41598-017-03171-4}

Sameh A et al.~2026. Digital phenotyping using wearable-determined physical behaviours and machine learning to detect depression and anxiety symptoms in a general population. Psychiatry Res. 364:117242. \url{https://doi.org/10.1016/j.psychres.2026.117242}

Zhai L, Zhang H, Zhang D. 2015. Sleep duration and depression among adults: a meta-analysis of prospective studies. Depress Anxiety. 32(9):664--670. \url{https://doi.org/10.1002/da.22386}

Zhao B et al.~2026. Sleep irregularity and depression among U.S. adults: an accelerometer-based cross-sectional study in NHANES. Sleep Health. 12(4):612--618. \url{https://doi.org/10.1016/j.sleh.2026.04.007}

\section*{Supplementary material}

Supplementary Tables S1 and S2 accompany this manuscript. Figures 1 and 2 are supplied as separate files and are embedded in the manuscript.

\end{document}

\maketitle
\section*{Supplementary Table S1. Survey-weighted P01 sensitivity models}

Survey-weighted sensitivity models used WTMEC2YR, SDMVSTRA, and SDMVPSU. P01 is on its raw 0--1 probability scale. Estimates are survey-weighted and are not directly comparable to the unweighted HC3 estimates in Table 2.

{\def\LTcaptype{none} % do not increment counter
\begin{longtable}[]{@{}lrrrrr@{}}
\toprule\noalign{}
Model & N & P01 β & SE & 95\% CI & p \\
\midrule\noalign{}
\endhead
\bottomrule\noalign{}
\endlastfoot
Model 1 & 4,508 & 10.197 & 1.912 & 6.122--14.272 & 2.40×10⁻⁴ \\
Model 2 & 4,048 & 5.867 & 2.025 & 1.550--10.184 & 0.0200 \\
\end{longtable}
}

\section*{Supplementary Table S2. P01 estimates by temporal resolution}

Each row is a separate HC3 OLS model with the same covariates as Model 1 (age, sex, and BMI). P01 was recalculated at each block resolution; the resulting probabilities are distinct measurements and are not assumed to be interchangeable.

{\def\LTcaptype{none} % do not increment counter
\begin{longtable}[]{@{}lrrrrr@{}}
\toprule\noalign{}
Resolution (min) & N & P01 β & HC3 SE & 95\% CI & p \\
\midrule\noalign{}
\endhead
\bottomrule\noalign{}
\endlastfoot
5 & 4,508 & 11.238 & 1.492 & 8.313--14.163 & 6.04×10⁻¹⁴ \\
10 & 4,508 & 10.127 & 1.413 & 7.356--12.898 & 9.07×10⁻¹³ \\
30 & 4,508 & 7.246 & 1.152 & 4.987--9.505 & 3.52×10⁻¹⁰ \\
60 & 4,508 & 4.415 & 0.974 & 2.506--6.325 & 5.93×10⁻⁶ \\
\end{longtable}
}